\documentclass[letterpaper]{article} % DO NOT CHANGE THIS
\usepackage{aaai2027}  % DO NOT CHANGE THIS
\usepackage[hyphens]{url}  % DO NOT CHANGE THIS
\usepackage{graphicx} % DO NOT CHANGE THIS
\usepackage{natbib}  % DO NOT CHANGE THIS AND DO NOT ADD ANY OPTIONS TO IT
\usepackage{caption} % DO NOT CHANGE THIS AND DO NOT ADD ANY OPTIONS TO IT
\usepackage{booktabs}
\usepackage{amsmath}
\usepackage{amssymb}
\usepackage{enumitem}
\nocopyright

\graphicspath{{figures/}}

\title{ByzPy: A Scalable Multi-Backend Actor System for Byzantine-Robust Learning}

\author{
    Jiahe Yan
}
\affiliations{
    Independent Researcher\\
    \texttt{jiaheyan027@gmail.com}
}

\begin{document}

\maketitle

\begin{abstract}
Byzantine machine learning studies how to train accurate models when some workers may behave arbitrarily due to corrupted data, faults, or adversarial control.
Despite substantial progress in algorithmic defenses, existing frameworks offer limited support for scalable and heterogeneous execution of Byzantine-resilient algorithms across realistic distributed training environments.
We present \textsc{ByzPy}, a multi-backend actor system that unifies robust aggregation, adversarial attacks, and distributed training under a composable programming model. \textsc{ByzPy}
introduces decentralized per-node scheduling, a heterogeneous actor pool, and unified communication channels to support parameter-server and peer-to-peer training across CPUs, GPUs, and remote machines.
It further enables efficient intra-operator parallelism through chunking and shared-memory tensor exchange. Experiments demonstrate that \textsc{ByzPy} closely reproduces the existing ByzFL framework's operator outputs and
end-to-end training behavior across execution backends, while accelerating compute-intensive robust aggregation by up to $17.6\times$. \textsc{ByzPy} also supports distributed training and executes large-model workloads that
exceed the memory capacity of ByzFL's monolithic implementation.
\end{abstract}

\begin{links}
    \link{Code}{https://github.com/Byzpy/byzpy}
\end{links}

\section{Introduction}
\label{sec:introduction}

Modern distributed learning scales training by splitting data across $n$ workers that repeatedly compute local updates and exchange messages.
Two canonical communication patterns are \emph{parameter-server (PS)} training~\citep{DBLP:conf/osdi/LiAPSAJLSS14} and \emph{peer-to-peer (P2P)} training~\citep{DBLP:journals/ftml/BoydPCPE11}.
In a PS architecture, workers send update messages (e.g., stochastic gradients) to a trusted server that aggregates them into a single direction and broadcasts an updated global model.
In a P2P architecture, there is no distinguished server; instead, each worker exchanges messages with its neighbors in a communication graph and updates its local model via neighborhood aggregation.

Distributed training improves scalability, but it also introduces the problem of Byzantine fault tolerance, where a subset of workers may be \emph{Byzantine}: they can deviate arbitrarily from the protocol and send malicious
or inconsistent messages, with identities unknown \emph{a priori}~\citep{DBLP:journals/toplas/LamportSP82}.
Averaging, which is the standard aggregation rule in distributed training, is vulnerable to even a single Byzantine worker~\citep{DBLP:conf/nips/BlanchardMGS17}.

Byzantine machine learning studies how to train models in the presence of Byzantine workers.
Most Byzantine-resilient learning methods can be viewed through three recurring components~\citep{DBLP:journals/csur/GuerraouiGP24}.
First, they design \emph{Gradient Aggregation Rules (GARs)} that replace naive averaging with robust aggregation that tolerates Byzantine workers.
Second, they formalize \emph{attack models} to evaluate defenses under adaptive adversaries.
Third, they address \emph{heterogeneous (non-IID) data}, where honest gradients can be naturally dispersed and thus mistaken as outliers by robust rules; a common approach is a
two-step pipeline that applies a (possibly local) \emph{pre-aggregation} step before robust aggregation.

Despite substantial algorithmic progress, existing Byzantine-learning frameworks remain primarily oriented toward algorithmic evaluation rather than realistic large-scale execution. Many implementations model clients, servers, attacks, and robust aggregation within a single process or simulation environment, which is convenient for studying algorithms but limits systems-oriented evaluation. In particular, they provide limited support for independently scheduled workers communicating across machines, decentralized peer-to-peer execution, and parallel execution of computationally expensive Byzantine operators.

ByzFL provides a comprehensive collection of Byzantine defenses,
attacks, and pre-aggregation methods, but primarily exposes an
in-process simulation abstraction without a distributed runtime
or fine-grained parallelization of robust operators~\citep{DBLP:journals/corr/abs-2505-24802}.
Krum~\citep{rouault2026krum} supports Byzantine learning experiments
in both centralized and decentralized settings, with automated
experiment orchestration, but lacks multi-machine execution
and fine-grained operator parallelization.
More general federated-learning frameworks such as
Flower~\citep{beutel2020flower}, FedML~\citep{he2020fedml}, and
FedScale~\citep{lai2022fedscale} support federated simulation and
distributed training, while general-purpose systems such as
Ray~\citep{moritz2018ray} and Spark~\citep{zaharia2016spark}
provide scalable distributed execution. However, these systems
are not designed around the combination of Byzantine-specific
aggregation rules, attacks, pre-aggregation pipelines,
decentralized training, and efficient parallel execution
of robust operators.

These gaps motivate a Byzantine-learning runtime that moves beyond single-process simulation: workers should be able to execute independently across machines, communicate through a unified interface, and parallelize expensive robust computation across available resources. In this paper, we present \textsc{ByzPy}, a multi-backend actor system that realizes these capabilities while unifying training, robust aggregation, pre-aggregation, and adversarial behaviors across both parameter-server and peer-to-peer settings. Its actor-based programming model spans single-machine and distributed execution and supports heterogeneous CPU, GPU, and remote actors.

Our contributions are threefold:
\begin{itemize}[leftmargin=*]
\item We introduce a decentralized actor-based runtime for Byzantine-resilient learning that supports both parameter-server and peer-to-peer execution, including independently scheduled workers and multi-machine message-driven training through a unified programming model.
\item We design a composable operator abstraction for robust aggregation, attacks, and pre-aggregation, together with two-level parallelism that distributes work across nodes and parallelizes expensive operators across heterogeneous CPU, GPU, and remote actors.
\item We validate \textsc{ByzPy} against the existing ByzFL framework across operators and end-to-end training, including CPU, GPU, heterogeneous, single-machine, and distributed execution settings. \textsc{ByzPy} preserves reference behavior while accelerating compute-intensive Byzantine operators by up to $17.6\times$, scaling parameter-server and peer-to-peer training to multiple machines, and enabling large workloads that do not fit in ByzFL's monolithic execution.
\end{itemize}

\section{System architecture}
\label{sec:architecture}

\begin{figure*}[t]
  \centering
  \includegraphics[width=0.65\textwidth]{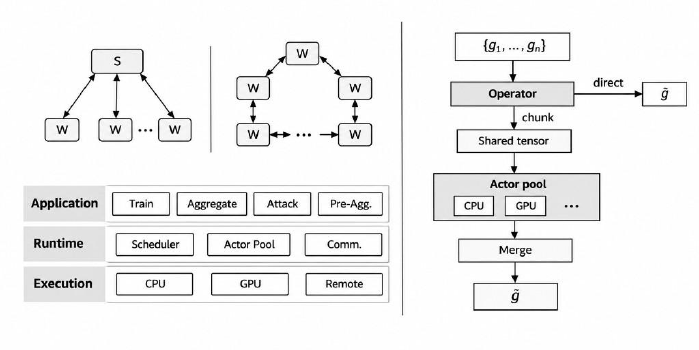}
  \caption{\textbf{ByzPy architecture and operator execution.}
  Left: Unified runtime for parameter-server and peer-to-peer training across heterogeneous backends.
  Right: Direct and chunked operator execution using shared memory and parallel actors.}
  \label{fig:byzpy-system}
\end{figure*}

\textsc{ByzPy} is designed around three principles:
\emph{(i) Decentralized scheduling:} each worker can act as an independent execution unit that makes progress based only on local state and received messages, enabling faithful P2P evaluation without a global orchestrator.
\emph{(ii) Two-level parallelism:} nodes progress concurrently, and within each node expensive aggregation/attack workloads can be decomposed into fine-grained tasks executed by an actor pool in parallel.
\emph{(iii) Heterogeneous execution:} components such as training, aggregation, and attack simulation may prefer different hardware and transports, so the runtime spans CPUs, GPUs, and remote servers.

Figure~\ref{fig:byzpy-system} left summarizes this system architecture.

\paragraph{Application layer.}
The application layer exposes PyTorch-compatible APIs for Byzantine machine learning, including robust aggregators, pre-aggregators, attacks, and training settings (parameter-server and peer-to-peer).
At its core is an \texttt{Operator} abstraction, which provides a uniform input/output interface and an execution strategy (\emph{direct} vs.\ \emph{chunked}).
Specialized base classes \texttt{Aggregator}, \texttt{Attack}, and \texttt{PreAggregator} extend \texttt{Operator} to encapsulate gradient aggregation rules, attack strategies, and pre-aggregation transformations.
Each API can run in \emph{direct mode} for lightweight experiments, or in a \emph{chunked mode} that splits computation into fine-grained tasks and executes them in parallel.
The API surface is extensible: users add new methods by implementing subclasses of \texttt{Aggregator}, \texttt{Attack}, or \texttt{PreAggregator}, while reusing the same scheduling and communication substrate.

\paragraph{Decentralized per-node schedulers.}
Each node can run an independent scheduler that drives local progress without a global orchestrator.
Nodes register \texttt{ComputationGraph} pipelines (DAGs) encoding local computations with data-dependency edges; the scheduler dispatches operators in topological order, decomposing parallelizable operators into subtasks for the actor pool with CPU/GPU affinity constraints.
This decentralized control plane enables faithful P2P experiments---where nodes advance based only on local state and received messages---and avoids a single scheduling bottleneck at scale.
In contrast, generic computing frameworks like Spark or Ray rely on logically centralized control planes, and ByzFL further collapses execution into a single process, limiting concurrency and precluding message-driven control flow.

\paragraph{Heterogeneous actor pool and unified channels.}
Each node can host an actor pool that encapsulates its compute resources (CPU threads, CPU processes, GPUs, and remote executors).
The actor pool executes scheduled tasks concurrently and enables two-level parallelism: nodes progress independently, and tasks within a node are parallelized across actors.
Actors interoperate via a channel abstraction with a uniform API regardless of backend type.
As a result, the same application logic can send data from a thread actor to a process actor, from a GPU actor to a thread actor, or between remote actors over TCP, without rewriting communication code.
This layer also is extensible: external runtimes (e.g., Spark or Ray) can be integrated by implementing a new actor backend that conforms to the same actor/channel interfaces, allowing \textsc{ByzPy} operators to run within those ecosystems without changing application-layer code.
Under the hood, the runtime selects an appropriate transport based on endpoint placement and payload type, while preserving a uniform programming model.
Concretely, \textsc{ByzPy} supports:
\begin{itemize}
  \item \textbf{In-process channel.} When two actors share a process, messages are delivered via in-memory queue mailboxes, minimizing overhead for fine-grained control flow.
  \item \textbf{Intra-host channel.} When actors reside on the same host but in different execution contexts, messages are routed through host-local endpoints; bulk tensors are referenced via shared-memory handles when applicable.
  \item \textbf{TCP channel.} When actors are placed on different hosts, messages are transmitted over TCP with lightweight framing, enabling portable inter-node communication and realistic distributed evaluation.
  \item \textbf{UCX channel.} When available, an RDMA-capable transport is used for device-resident tensors across nodes, providing a fast path for GPU-to-GPU exchange in bandwidth-intensive pipelines.
\end{itemize}

\paragraph{Shared-memory tensor store.}
To support low-overhead intra-host parallelism, \textsc{ByzPy} includes a shared-memory tensor store for large tensor payloads.
Instead of transmitting these payloads through general-purpose message channels, \textsc{ByzPy} publishes tensors into host shared memory and exchanges compact, serializable handles that encode location and metadata (e.g., dtype, shape, and offsets).
Parallel subtasks on the same host use these handles to reference the same underlying data, reducing copy/serialization overhead and improving throughput for compute-intensive aggregators and attacks.

\section{Life of an operator}
\label{sec:life-of-operator}
We illustrate the execution pipeline from user invocation to completion using coordinate-wise median aggregation as a concrete example.
Figure~\ref{fig:byzpy-system} right shows this path.
When a user invokes the API, the runtime first checks whether an actor pool is configured and whether the operator supports parallel subtasks.
If both conditions hold, execution proceeds through five stages: \emph{(i) tensor preparation and chunking, (ii) shared-memory publication, (iii) asynchronous task scheduling, (iv) parallel actor execution, and (v) result assembly.}

\paragraph{Tensor preparation and chunking.}
The operator flattens input gradients (potentially from different tensor backends) into a uniform 2D array where each row represents one gradient vector.
For coordinate-wise median over $n$ gradients with $d$ features, this yields an $n \times d$ matrix.
\textsc{ByzPy} uses a built-in adaptive heuristic to determine chunk boundaries based on pool size $p$: when data is sufficiently large, the system targets roughly $4p$ (configurable) concurrent subtasks to saturate workers while avoiding tiny fragments; for smaller inputs, users can specify a chunk size $c$ directly.
For example, with $d = 65{,}536$ features and $p = 4$ workers, the heuristic targets $4p = 16$ subtasks, yielding chunks of approximately $\lfloor 65{,}536 / 16 \rfloor = 4096$ features per subtask.

\paragraph{Shared-memory publication.}
Once chunk boundaries are determined, the operator publishes the flattened tensor into host shared memory, obtaining a compact handle that encodes the shared-memory segment name, tensor shape, and data type.
This handle (typically a few hundred bytes) is then attached to each subtask descriptor, rather than copying the full tensor data (potentially megabytes or gigabytes).
The publication step performs a single copy of the tensor data into shared memory; all subsequent subtask executions reference this shared segment via memory-mapped views, eliminating redundant serialization and copy overhead.

\paragraph{Asynchronous task scheduling.}
When an operator is executed by the scheduler, it schedules its subtasks asynchronously using a windowed execution model that maintains up to $8p$ concurrent tasks in flight (configurable via operator metadata).
As subtasks complete, the operator immediately dispatches the next pending subtask from the iterator, ensuring continuous worker utilization.
This non-blocking approach overlaps I/O, computation, and scheduling, preventing worker starvation while bounding memory usage through the concurrency window.
Task affinity hints (e.g., \texttt{"gpu"} or \texttt{"cpu"}) guide worker selection by the actor pool.
If no matching worker is available, the pool waits until an appropriate worker becomes idle.

\paragraph{Parallel actor execution and result assembly.}
Each subtask is dispatched to an available worker actor from the pool, which opens the shared-memory tensor via the handle, reads its slice, and returns a partial result.
Multiple workers execute different chunks concurrently without explicit synchronization during read-only access.
Partial results are collected in index order, assembled into the final gradient, reshaped to the original tensor, and the shared-memory segment is released.

\paragraph{Direct mode fallback.}
If no actor pool is configured or the pool has only one worker, the runtime bypasses chunking and executes the operator directly on the calling thread, avoiding overhead for small inputs while preserving the same operator implementation.

\section{Evaluation}
\label{sec:evaluation}

We evaluate \textsc{ByzPy} in four parts: operator latency and scaling on CPU and GPU to measure parallel speedup and output fidelity (\S\ref{subsec:eval_operators}); MNIST training under attack across CPU and heterogeneous CPU/GPU pools to verify backend consistency (\S\ref{subsec:eval_correctness}); parameter-server and peer-to-peer training across up to 65 machines to evaluate distributed execution (\S\ref{subsec:eval_distributed}); and CIFAR-10 with ResNet-18 and ResNet-50 to assess end-to-end robustness behavior and large-model memory feasibility (\S\ref{subsec:eval_cifar}).
The evaluated operators are coordinate-wise trimmed mean (CwTM) and median~\citep{DBLP:conf/icml/YinCRB18}, Multi-Krum~\citep{DBLP:conf/nips/BlanchardMGS17}, MoNNA~\citep{DBLP:conf/icml/FarhadkhaniGGHP23}, centered clipping~\citep{DBLP:conf/icml/KarimireddyHJ21}, mean around median (MeaMed)~\citep{DBLP:journals/corr/abs-1802-10116}, comparative gradient elimination~\citep{DBLP:journals/corr/abs-2008-04699}, and nearest-neighbor mixing~\citep{DBLP:conf/aistats/AllouahFGGPS23}.
Attacks in the training sections are sign flip, Empire~\citep{DBLP:conf/uai/XieKG19}, and Little~\citep{DBLP:conf/nips/BaruchBG19}.
CPU runs use one 8-vCPU, 16\,GB host.
GPU runs use one RTX 3090 (24\,GB).
Distributed runs use AWS EC2 \texttt{c6i.large} instances within a single Availability Zone; the 65-machine configuration places one client on each instance.
Unless otherwise specified, MNIST experiments use SGD with learning rate $0.05$ and momentum $0.9$, batch size $64$, and one local step per client per round; the CIFAR-10 settings are stated in \S\ref{subsec:eval_cifar}.
We fix the random seed to 2 for all training experiments.
Latency is reported as mean$\pm$sample standard deviation over ten timed runs. Speedup is computed from the means as the ratio of ByzFL latency to \textsc{ByzPy} latency: values above $1\times$ indicate that \textsc{ByzPy} is faster, $1\times$ indicates equal latency, and values below $1\times$ indicate that \textsc{ByzPy} is slower.

\subsection{Operator Performance and Scaling}
\label{subsec:eval_operators}

Tables~\ref{tab:latency_full} and~\ref{tab:latency_gpu} use $n=65$ vectors; Table~\ref{tab:scaling} varies $n$ and $d$ as stated in its caption.
CwTM, MoNNA, MeaMed, and CGE use $f=8$ and $d=65{,}536$.
Multi-Krum uses $f=20$, $q=n-f=45$, and $d=65{,}536$.
Centered clipping uses $10$ iterations with $\tau=0.1$.
Coordinate-wise median uses $d=65{,}536$.
Nearest-neighbor mixing uses $f=32$ and $d=4{,}096$.
On CPU the pool is 2, 4, or 6 processes.
On GPU, tensors live on the device and the device is synchronized at both ends of the timed call.
``---'' means ByzFL has no implementation.

\begin{figure}[t]
\centering
\includegraphics[width=\linewidth,height=1.55in,keepaspectratio]{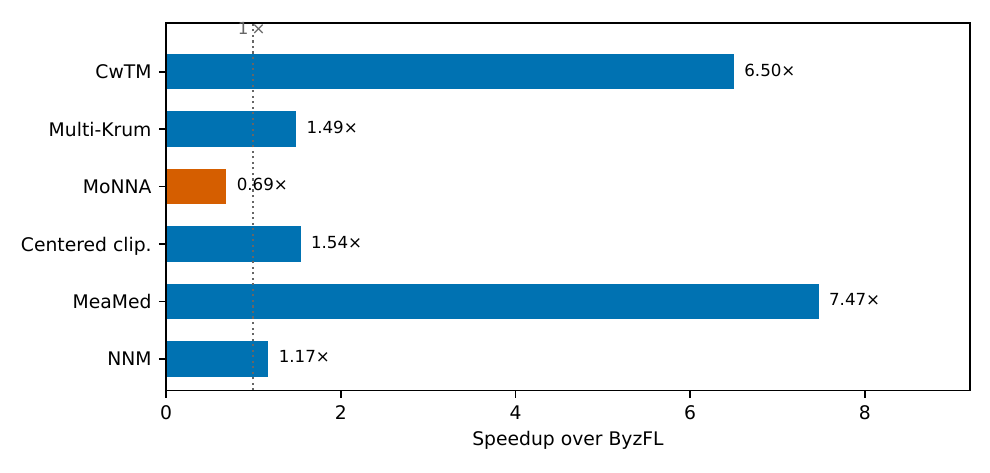}
\caption{Best speedup over ByzFL in Table~\ref{tab:latency_full}. CwTM uses four workers, nearest-neighbor mixing uses two, and the other bars use six. The dotted line is $1\times$.}
\label{fig:cpu_bars}
\end{figure}

On CPU, \textsc{ByzPy} provides the largest gains for compute-intensive operators, while lightweight operators are increasingly dominated by process-pool and dispatch overhead (Table~\ref{tab:latency_full}, Figure~\ref{fig:cpu_bars}). CwTM and MeaMed benefit most from parallel execution, reaching $6.50\times$ and $7.47\times$ speedup, respectively. Centered clipping and Multi-Krum obtain more modest gains of $1.54\times$ and $1.49\times$, while nearest-neighbor mixing remains near parity with ByzFL. MoNNA is slower under pooling ($0.69\times$), indicating that its computation is too short to amortize the parallelization overhead at this problem size. Across all operators implemented by ByzFL, \textsc{ByzPy} preserves the reference output to within a maximum absolute error of $2.5\times10^{-7}$. CGE and coordinate-wise median have no ByzFL baseline.

\begin{table}[t]
\centering
\caption{CPU operator latency at $n=65$, in milliseconds (mean$\pm$std over 10 timed calls). Max $|\Delta|$ is the maximum element-wise absolute difference between ByzFL and any pool configuration.}
\label{tab:latency_full}
\setlength{\tabcolsep}{3.5pt}
\resizebox{\linewidth}{!}{%
\begin{tabular}{lrrrrr}
\toprule
Operator & ByzFL & Pool $\times2$ & Pool $\times4$ & Pool $\times6$ & max $|\Delta|$ \\
\midrule
CwTM & $217.0{\pm}3.0$ & $39.2{\pm}0.4$ & $33.4{\pm}0.8$ & $34.4{\pm}0.6$ & $2.2\times10^{-7}$ \\
Multi-Krum & $47.2{\pm}3.1$ & $47.2{\pm}2.4$ & $32.5{\pm}0.4$ & $31.6{\pm}0.5$ & $1.8\times10^{-7}$ \\
MoNNA & $19.4{\pm}2.9$ & $34.0{\pm}1.1$ & $29.3{\pm}0.9$ & $28.3{\pm}0.3$ & $2.4\times10^{-7}$ \\
Centered clipping & $135.0{\pm}1.7$ & $123.1{\pm}1.9$ & $88.9{\pm}2.5$ & $87.7{\pm}0.9$ & $2.5\times10^{-7}$ \\
MeaMed & $455.9{\pm}16.7$ & $104.0{\pm}4.0$ & $69.0{\pm}5.4$ & $61.0{\pm}3.1$ & $2.1\times10^{-7}$ \\
CGE & --- & $57.8{\pm}3.0$ & $54.3{\pm}2.0$ & $52.1{\pm}1.3$ & --- \\
Coordinate-wise median & --- & $38.3{\pm}0.6$ & $31.4{\pm}0.9$ & $31.6{\pm}1.0$ & --- \\
Nearest-neighbor mixing & $9.5{\pm}0.1$ & $8.1{\pm}0.2$ & $8.2{\pm}0.2$ & $8.7{\pm}0.1$ & $1.8\times10^{-7}$ \\
\bottomrule
\end{tabular}%
}
\end{table}

\begin{figure}[t]
\centering
\includegraphics[width=\linewidth,height=1.55in,keepaspectratio]{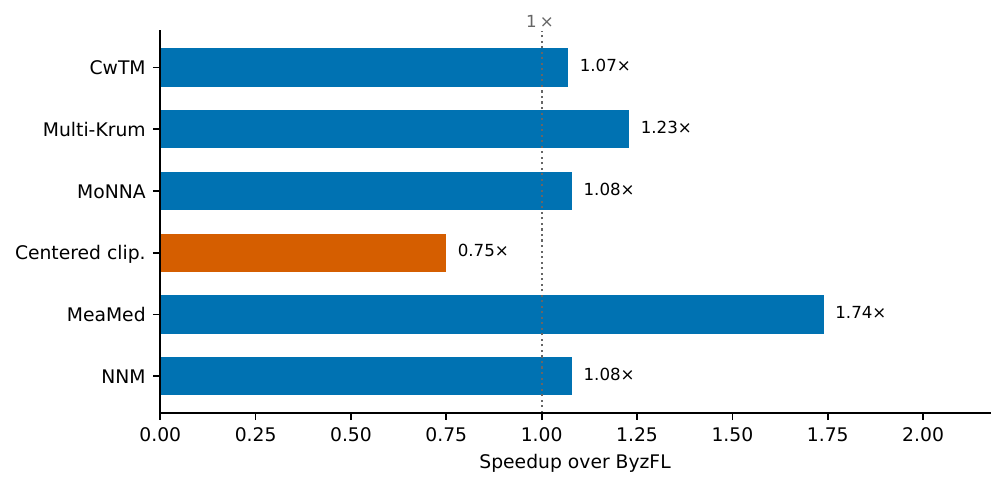}
\caption{Speedup over ByzFL on one RTX 3090, from Table~\ref{tab:latency_gpu}. The dotted line is $1\times$.}
\label{fig:gpu_bars}
\end{figure}

On a single GPU, \textsc{ByzPy}'s direct operator implementations are also generally more efficient than ByzFL, demonstrating competitive performance even without intra-operator parallelism (Table~\ref{tab:latency_gpu}, Figure~\ref{fig:gpu_bars}). \textsc{ByzPy} is faster on five of the six shared operators, with speedups ranging from $1.07\times$ to $1.74\times$. MeaMed achieves the largest improvement ($1.74\times$), while centered clipping is slower ($0.75\times$). All GPU outputs closely match ByzFL, with maximum absolute error at most $2.4\times10^{-7}$.

\begin{table}[t]
\centering
\caption{GPU operator latency on one RTX 3090, in milliseconds (mean$\pm$std over 10 timed calls). ByzPy is direct execution on CUDA tensors. Max $|\Delta|$ is the maximum element-wise absolute difference between ByzFL and ByzPy.}
\label{tab:latency_gpu}
\small
\setlength{\tabcolsep}{4pt}
\resizebox{\linewidth}{!}{%
\begin{tabular}{lrrr}
\toprule
Operator & ByzFL & ByzPy & max $|\Delta|$ \\
\midrule
CwTM & $1.378{\pm}0.004$ & $1.289{\pm}0.003$ & $0$ \\
Multi-Krum & $0.558{\pm}0.049$ & $0.454{\pm}0.006$ & $0$ \\
MoNNA & $0.376{\pm}0.048$ & $0.347{\pm}0.001$ & $0$ \\
Centered clipping & $1.631{\pm}0.124$ & $2.168{\pm}0.002$ & $3.0\times10^{-8}$ \\
MeaMed & $3.650{\pm}0.124$ & $2.103{\pm}0.003$ & $0$ \\
CGE & --- & $0.334{\pm}0.005$ & --- \\
Coordinate-wise median & --- & $0.598{\pm}0.011$ & --- \\
Nearest-neighbor mixing & $0.414{\pm}0.033$ & $0.382{\pm}0.006$ & $2.4\times10^{-7}$ \\
\bottomrule
\end{tabular}%
}
\end{table}

\begin{figure}[ht]
\centering
\includegraphics[width=\linewidth]{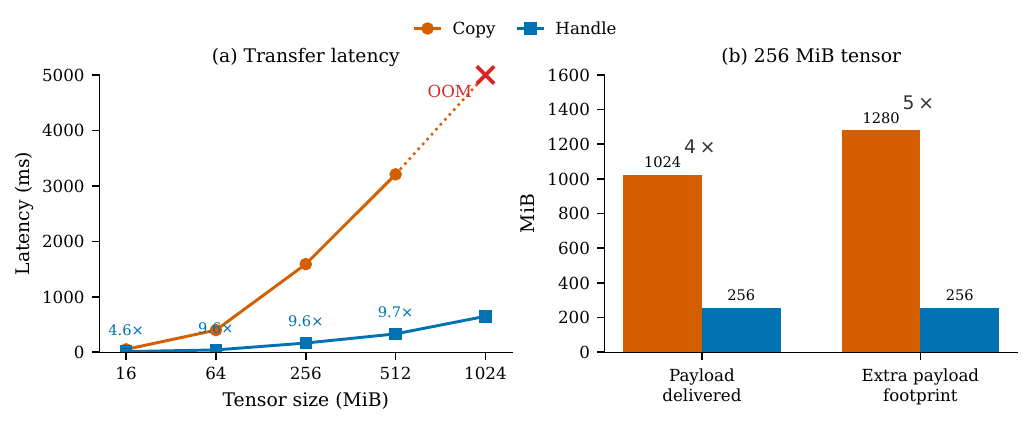}
\caption{Shared-memory handle versus a pickled copy to each of four workers. (a)~Transfer latency against tensor size (evenly spaced categories). Each label is the handle speedup. The red cross is the 1024\,MiB pickled copy, which was killed by the OOM killer. (b)~Payload delivered and extra payload footprint at 256\,MiB, computed from the payload layout.}
\label{fig:shm}
\end{figure}

A key optimization underlying efficient intra-operator parallelism is avoiding repeated copies of large input tensors. To isolate the effect of this optimization, we ablate \textsc{ByzPy}'s shared-memory tensor store against a baseline that serializes a separate tensor copy to each worker. The shared-memory path publishes the input once and passes compact handles to worker processes. At 256\,MiB, this reduces dispatch latency from $1589.0{\pm}18.4$\,ms to $166.3{\pm}4.8$\,ms ($9.6\times$) and reduces extra payload footprint from 1280\,MiB to 256\,MiB (Figure~\ref{fig:shm}, Table~\ref{tab:shm}). At 1024\,MiB, the shared-memory path completes in $648.4{\pm}4.4$\,ms, while replicating the tensor across four workers exceeds the memory capacity of the 16\,GB host.

\begin{table}[ht]
\centering
\caption{Shared-memory handle versus a pickled copy to each of four workers, on the 8-vCPU CPU host. Latency is mean$\pm$std over ten timed calls, in milliseconds. Payload delivered and extra payload footprint are MiB. Payload delivered is the sum of the bytes sent to the four workers. Extra payload footprint is the additional payload resident beside the source tensor: the pickled buffer plus one private tensor in each worker, or one shared segment. The 1024\,MiB copy does not complete.}
\label{tab:shm}
\small
\setlength{\tabcolsep}{3pt}
\resizebox{\linewidth}{!}{%
\begin{tabular}{lrrrrrr}
\toprule
Tensor & Copy ms & Handle ms & \multicolumn{2}{c}{Payload delivered} & \multicolumn{2}{c}{Extra payload footprint} \\
\cmidrule(lr){4-5}\cmidrule(lr){6-7}
& & & Copy & Handle & Copy & Handle \\
\midrule
16 MiB & $52.2{\pm}4.8$ & $11.4{\pm}1.3$ & 64 & 16 & 80 & 16 \\
64 MiB & $398.9{\pm}11.6$ & $41.6{\pm}0.3$ & 256 & 64 & 320 & 64 \\
256 MiB & $1589.0{\pm}18.4$ & $166.3{\pm}4.8$ & 1024 & 256 & 1280 & 256 \\
512 MiB & $3208.6{\pm}29.5$ & $331.1{\pm}3.0$ & 2048 & 512 & 2560 & 512 \\
1024 MiB & --- & $648.4{\pm}4.4$ & --- & 1024 & --- & 1024 \\
\bottomrule
\end{tabular}%
}
\end{table}

\begin{figure}[ht]
\centering
\includegraphics[width=\linewidth]{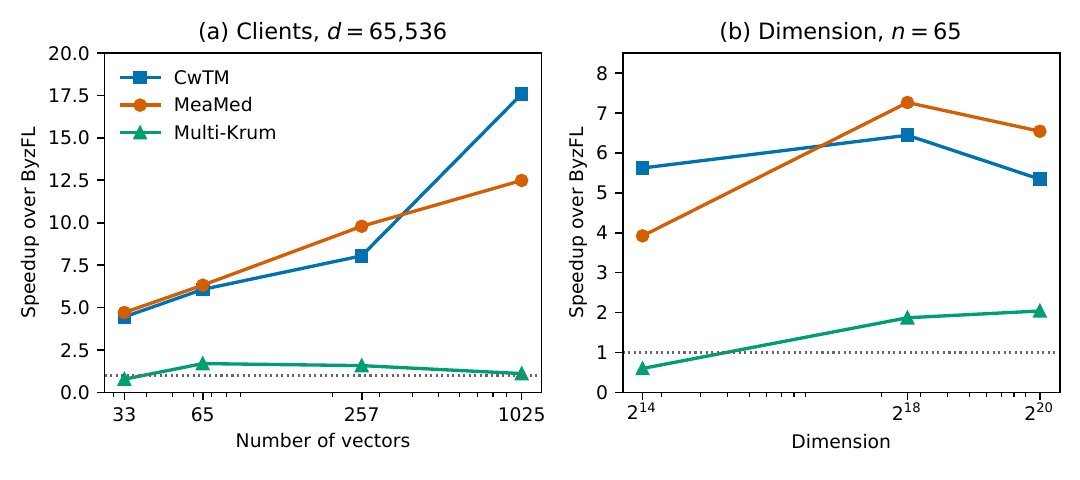}
\caption{Speedup of pool $\times4$ over ByzFL, from Table~\ref{tab:scaling}. The dotted line is $1\times$. Each panel has its own vertical scale.}
\label{fig:scaling}
\end{figure}

We next examine how the benefits of chunked parallel execution change with workload size. As the number and dimensionality of input vectors increase, computation increasingly dominates scheduling overhead, and the compute-heavy coordinate-wise operators benefit more from the worker pool (Table~\ref{tab:scaling}, Figure~\ref{fig:scaling}). At $n=1{,}025$, four workers accelerate CwTM by $17.58\times$ and MeaMed by $12.49\times$ over ByzFL. CwTM also maintains $5.34$--$6.44\times$ speedup as dimensionality increases, whereas Multi-Krum shows smaller and less consistent gains, reaching $2.04\times$ at $d=2^{20}$.

\begin{table}[ht]
\centering
\caption{CPU scaling, in milliseconds (mean$\pm$std over 10 timed calls). ByzPy is pool $\times4$. Parentheses are the speedups in Figure~\ref{fig:scaling}, from the means. CwTM and MeaMed use $f=8$. Multi-Krum uses $f=\lfloor n/4\rfloor$ and $q=n-f$. The client rows fix $d=65{,}536$. The dimension rows fix $n=65$.}
\label{tab:scaling}
\small
\setlength{\tabcolsep}{4pt}
\begin{tabular}{lrr}
\toprule
Setting & ByzFL & Pool $\times4$ \\
\midrule
CwTM, $n=33$ & $88.6{\pm}3.2$ & $19.9{\pm}0.4$ (4.45$\times$) \\
CwTM, $n=65$ & $207.7{\pm}0.9$ & $34.2{\pm}1.2$ (6.07$\times$) \\
CwTM, $n=257$ & $1224.2{\pm}16.0$ & $152.1{\pm}9.5$ (8.05$\times$) \\
CwTM, $n=1025$ & $9559.1{\pm}169.3$ & $543.8{\pm}11.5$ (17.58$\times$) \\
\midrule
CwTM, $d=2^{14}$ & $50.6{\pm}0.5$ & $9.0{\pm}0.1$ (5.62$\times$) \\
CwTM, $d=2^{18}$ & $899.8{\pm}23.3$ & $139.7{\pm}4.4$ (6.44$\times$) \\
CwTM, $d=2^{20}$ & $4045.9{\pm}60.4$ & $758.0{\pm}33.8$ (5.34$\times$) \\
\midrule
MeaMed, $n=33$ & $170.1{\pm}1.1$ & $36.1{\pm}1.0$ (4.71$\times$) \\
MeaMed, $n=65$ & $475.0{\pm}13.0$ & $75.1{\pm}6.3$ (6.32$\times$) \\
MeaMed, $n=257$ & $2762.9{\pm}46.5$ & $282.3{\pm}10.6$ (9.79$\times$) \\
MeaMed, $n=1025$ & $16059.8{\pm}460.0$ & $1286.3{\pm}28.2$ (12.49$\times$) \\
\midrule
MeaMed, $d=2^{14}$ & $102.3{\pm}0.7$ & $26.1{\pm}0.6$ (3.92$\times$) \\
MeaMed, $d=2^{18}$ & $2119.0{\pm}31.7$ & $291.8{\pm}11.5$ (7.26$\times$) \\
MeaMed, $d=2^{20}$ & $9027.6{\pm}45.5$ & $1380.7{\pm}56.4$ (6.54$\times$) \\
\midrule
Multi-Krum, $n=33$ & $13.5{\pm}0.3$ & $17.3{\pm}0.3$ (0.78$\times$) \\
Multi-Krum, $n=65$ & $53.1{\pm}7.1$ & $31.3{\pm}0.6$ (1.70$\times$) \\
Multi-Krum, $n=257$ & $321.6{\pm}4.5$ & $203.1{\pm}7.0$ (1.58$\times$) \\
Multi-Krum, $n=1025$ & $1954.8{\pm}9.7$ & $1764.5{\pm}32.0$ (1.11$\times$) \\
\midrule
Multi-Krum, $d=2^{14}$ & $6.2{\pm}0.2$ & $10.3{\pm}0.2$ (0.60$\times$) \\
Multi-Krum, $d=2^{18}$ & $240.7{\pm}31.1$ & $128.9{\pm}2.0$ (1.87$\times$) \\
Multi-Krum, $d=2^{20}$ & $1137.7{\pm}10.6$ & $556.6{\pm}9.4$ (2.04$\times$) \\
\bottomrule
\end{tabular}
\end{table}

\subsection{Backend Correctness under Byzantine Attacks}
\label{subsec:eval_correctness}

To assess whether execution backend choices affect Byzantine training behavior, we train a small CNN (about $4.2\times10^{5}$ parameters) on IID MNIST for 30 rounds with $n=65$ and $f=13$. Multi-Krum uses $q=n-f=52$. Throughout our training comparisons, we follow ByzFL's $q=n-f$ convention to enable direct framework comparisons. We evaluate three attacks: sign flip negates each Byzantine client's gradient, while Empire and Little construct a malicious update from the honest gradients and replicate it across Byzantine clients.

To isolate backend effects, each experiment uses the same attacked client updates and differs only in how aggregation is executed: ByzFL, a four-process \textsc{ByzPy} pool, or a heterogeneous \textsc{ByzPy} pool containing thread, process, and GPU actors.

Across all nine aggregator--attack combinations, the three execution settings agree within $0.001$ test accuracy (Table~\ref{tab:mnist_seed2}). The largest observed difference is $0.0006$ for Multi-Krum under Little ($0.6099$ for the four-process pool versus $0.6093$ for ByzFL). These results show that \textsc{ByzPy}'s process and heterogeneous execution backends preserve the training behavior of the reference implementation under Byzantine attacks.

\begin{table}[ht]
\centering
\caption{MNIST test accuracy after 30 rounds. Pool $\times4$ aggregates with four processes. Hetero. is one thread actor, one process actor, and one GPU actor.}
\label{tab:mnist_seed2}
\small
\setlength{\tabcolsep}{4pt}
\begin{tabular}{llrrr}
\toprule
Aggregator & Attack & ByzFL & Pool $\times4$ & Hetero. \\
\midrule
CwTM & Sign flip & 0.7597 & 0.7598 & 0.7599 \\
CwTM & Empire & 0.7353 & 0.7353 & 0.7352 \\
CwTM & Little & 0.6999 & 0.7000 & 0.7003 \\
MeaMed & Sign flip & 0.7382 & 0.7385 & 0.7380 \\
MeaMed & Empire & 0.7506 & 0.7506 & 0.7506 \\
MeaMed & Little & 0.7769 & 0.7768 & 0.7773 \\
Multi-Krum & Sign flip & 0.4988 & 0.4988 & 0.4991 \\
Multi-Krum & Empire & 0.6540 & 0.6540 & 0.6540 \\
Multi-Krum & Little & 0.6093 & 0.6099 & 0.6097 \\
\bottomrule
\end{tabular}
\end{table}

\subsection{Multi-Machine Distributed Execution}
\label{subsec:eval_distributed}

We extend the same Byzantine training workload from a single host to distributed parameter-server (PS) and peer-to-peer (P2P) execution. We use the same MNIST CNN with CwTM, $f=13$, and sign flip for 30 rounds over TCP, while fixing the client count at $65$.

The single-machine configuration places all clients on the 8-vCPU host. Distributed configurations use AWS EC2 \texttt{c6i.large} instances and spread the same 65 clients across 5, 13, or 65 machines, corresponding to 13, 5, or 1 client per machine. Each machine runs one actor-server process hosting its local client actors. In PS training, workers compute gradients and a separate 8-vCPU driver performs aggregation. In P2P training, no central driver is used: the clients form an all-to-all topology, where each node exchanges updates with every other node and performs aggregation locally.

Both execution modes preserve training behavior across deployment sizes (Table~\ref{tab:fleet}). P2P produces identical test accuracy at every reported checkpoint across all four layouts, while PS round-30 accuracy ranges from $0.7436$ to $0.7680$.

\begin{figure}[t]
\centering
\includegraphics[width=\linewidth]{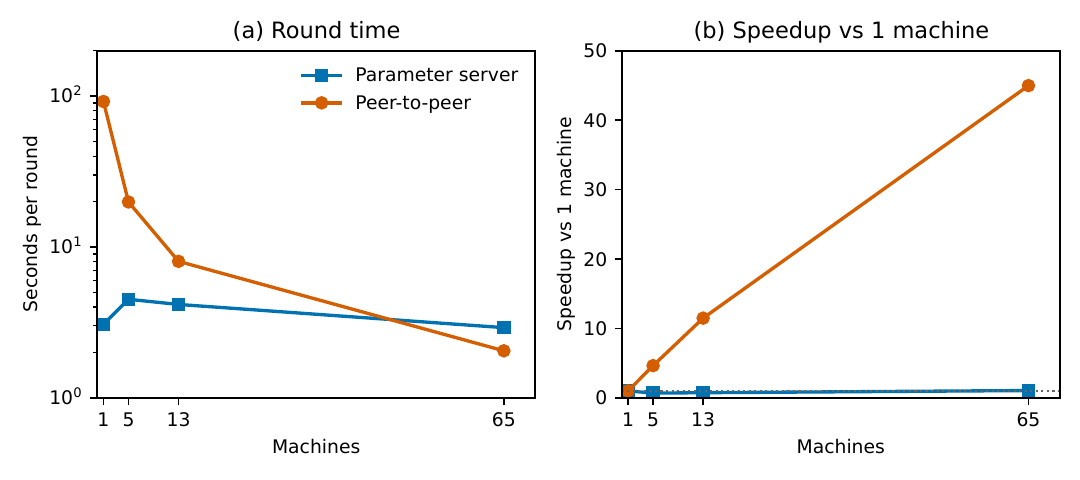}
\caption{Left: seconds per round on a log scale. Right: speedup against the one-machine layout of the same program.}
\label{fig:fleet_time}
\end{figure}

The two communication patterns exhibit different scaling behavior (Figure~\ref{fig:fleet_time}). P2P round time decreases from 92.2\,s on one machine to 2.05\,s on 65 machines, a $45.0\times$ reduction, as computation and all-to-all communication are distributed across increasingly more hosts. In contrast, PS round time remains near the single-machine baseline, from 3.07\,s on one machine to 2.92\,s on 65 machines, because aggregation remains centralized at the driver. Intermediate PS layouts are slower (4.50\,s on 5 machines and 4.16\,s on 13 machines) because the synchronous barrier is determined by the slowest worker. These results show that \textsc{ByzPy} supports the same training workload across single-machine and multi-machine PS and P2P deployments while exposing the distinct scaling behavior of the two execution architectures.

\begin{table}[!ht]
\centering
\caption{Test accuracy for coordinate-wise trimmed mean under sign flip. The client count is 65. One host is the 8-vCPU machine. The other rows are \texttt{c6i.large} workers with the clients packed evenly. Seconds per round are the mean of rounds 2--30.}
\label{tab:fleet}
\small
\setlength{\tabcolsep}{3pt}
\resizebox{\linewidth}{!}{%
\begin{tabular}{llrrrr}
\toprule
Program & Layout & R10 & R20 & R30 & s/round \\
\midrule
PS & 1 machine & 0.3393 & 0.5746 & 0.7459 & 3.07 \\
PS & 5 machines & 0.3298 & 0.5766 & 0.7680 & 4.50 \\
PS & 13 machines & 0.3244 & 0.5788 & 0.7436 & 4.16 \\
PS & 65 machines & 0.3360 & 0.5678 & 0.7584 & 2.92 \\
\midrule
P2P & 1 machine & 0.3474 & 0.5841 & 0.7401 & 92.2 \\
P2P & 5 machines & 0.3474 & 0.5841 & 0.7401 & 19.88 \\
P2P & 13 machines & 0.3474 & 0.5841 & 0.7401 & 8.03 \\
P2P & 65 machines & 0.3474 & 0.5841 & 0.7401 & 2.05 \\
\bottomrule
\end{tabular}%
}
\end{table}

\subsection{End-to-end Byzantine-resilient training}
\label{subsec:eval_cifar}

We evaluate end-to-end training on CIFAR-10 with ResNet-18. The model uses the standard CIFAR stem and is trained for 200 epochs with SGD at learning rate $0.1$, momentum $0.9$, and weight decay $5\times10^{-4}$, with $10\times$ learning-rate drops after epochs 100 and 150. Training uses random crops with padding 4, horizontal flips, and standard CIFAR normalization.

For the primary comparison, we use $n=5$ and $f=1$. Each SGD step draws a minibatch of 130 images and partitions it evenly across the five clients. We compare ByzFL and \textsc{ByzPy} using Average, CwTM, Multi-Krum ($q=n-f$), and MeaMed, both without attack and under Empire with scale $-(n-f)/f=-4$. Paired runs use the same initialization, data order, augmentation draws, and honest gradients; the only difference is whether aggregation is executed by ByzFL or \textsc{ByzPy}.

\begin{figure}[ht]
\centering
\includegraphics[width=\linewidth]{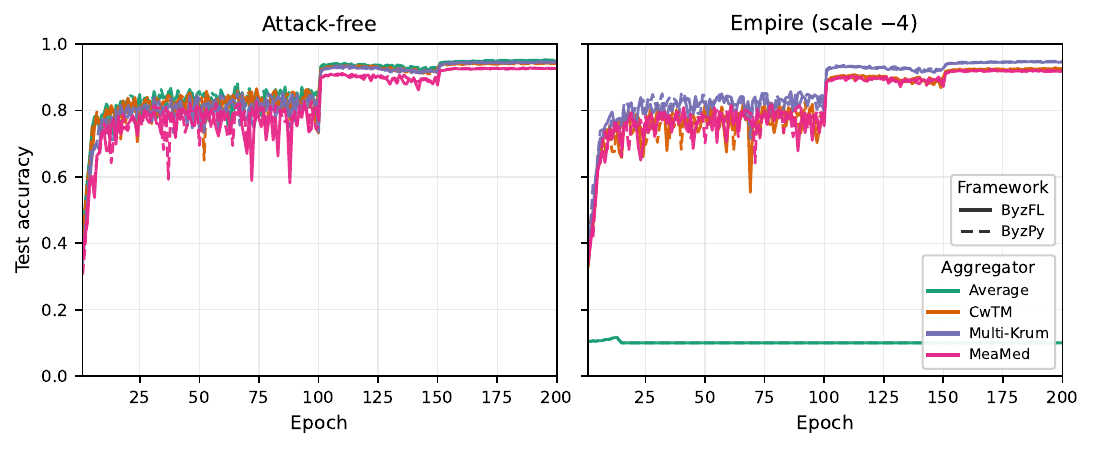}
\caption{CIFAR-10 ResNet-18 test accuracy against epoch, $n=5$, $f=1$. Color encodes the aggregator; solid curves are ByzFL and dashed curves are \textsc{ByzPy}. Left: attack-free. Right: Empire with scale $-4$.}
\label{fig:cifar}
\end{figure}

The two frameworks produce closely matching training behavior (Figure~\ref{fig:cifar}, Table~\ref{tab:cifar_n5}). Across all attack-free and Empire settings, final test accuracy differs by at most $0.4$ percentage points. Under Empire, Average collapses to chance accuracy ($10\%$) on both frameworks, while the robust aggregators reach $91.8$--$94.8\%$. Thus, \textsc{ByzPy} reproduces both the attack-free behavior and the effectiveness of the robust aggregators observed in ByzFL.

\begin{table}[ht]
\centering
\caption{CIFAR-10 ResNet-18 test accuracy after 200 epochs, $n=5$, $f=1$. Empire uses scale $-4$.}
\label{tab:cifar_n5}
\small
\setlength{\tabcolsep}{5pt}
\begin{tabular}{llrr}
\toprule
Attack & Aggregator & ByzFL & \textsc{ByzPy} \\
\midrule
None & Average & 0.9500 & 0.9525 \\
None & CwTM & 0.9433 & 0.9423 \\
None & Multi-Krum & 0.9457 & 0.9461 \\
None & MeaMed & 0.9265 & 0.9267 \\
Empire & Average & 0.1000 & 0.1000 \\
Empire & CwTM & 0.9258 & 0.9274 \\
Empire & Multi-Krum & 0.9466 & 0.9482 \\
Empire & MeaMed & 0.9215 & 0.9178 \\
\bottomrule
\end{tabular}
\end{table}

We further evaluate the frameworks with Little~\citep{DBLP:conf/nips/BaruchBG19} using $n=15$ and $f=5$. Unlike Empire, Little perturbs updates within the natural variation of honest gradients rather than producing obvious outliers.

Under Little, Average reaches only $17$--$19\%$ accuracy, while CwTM, Multi-Krum, and MeaMed converge to chance on both frameworks (Table~\ref{tab:cifar_little}). \textsc{ByzPy} therefore reproduces the same attack outcomes observed in ByzFL: the robust aggregators withstand Empire but are driven to chance accuracy under this Little configuration.

\begin{table}[ht]
\centering
\caption{CIFAR-10 ResNet-18 under Little after 200 epochs, $n=15$, $f=5$, Multi-Krum $q=n-f=10$.}
\label{tab:cifar_little}
\small
\setlength{\tabcolsep}{5pt}
\begin{tabular}{llrr}
\toprule
Attack & Aggregator & ByzFL & \textsc{ByzPy} \\
\midrule
Little & Average & 0.1864 & 0.1717 \\
Little & CwTM & 0.1000 & 0.1000 \\
Little & Multi-Krum & 0.1025 & 0.1000 \\
Little & MeaMed & 0.1000 & 0.1000 \\
\bottomrule
\end{tabular}
\end{table}

Finally, chunked execution enables larger models that exceed the memory requirements of ByzFL's monolithic implementation. With ResNet-50, $n=65$, $f=13$, and sign flip on the same RTX 3090, ByzFL applies CwTM by sorting all 65 gradients in a single \texttt{torch.sort}. The resulting int64 sort index requires an 11.39\,GiB allocation, while only 6.02\,GiB remains free, causing the run to fail before the first round. \textsc{ByzPy} instead sorts slices of $262{,}144$ coordinates and completes the same workload. This demonstrates that chunked execution provides not only parallel speedup but also memory scalability for larger Byzantine-learning workloads.

\section{Limitations and future work}
\label{sec:limitations}

Our evaluation highlights several limitations and opportunities for future work.

First, intra-operator parallelism is most effective for sufficiently expensive operators. Lightweight operators can be dominated by shared-memory publication, scheduling, and dispatch overhead. For example, MoNNA is slower under process-pool execution. Future work could use adaptive execution policies that choose between direct, threaded, process, and GPU execution based on operator and input characteristics, as well as specialized kernels for short-running operators.

% Second, \textsc{ByzPy} currently provides its own scheduler, actor pool, and communication runtime. Its layered architecture separates application-level Byzantine operators from scheduling, execution, and communication, making it possible to integrate alternative runtime backends without changing the operator interface. Future integrations with systems such as Ray or Spark could reuse mature capabilities for cluster scheduling, elasticity, resource management, and failure recovery while preserving \textsc{ByzPy}'s Byzantine-learning abstractions.

Second, our multi-machine experiments are limited to at most 65 machines within a single AWS Availability Zone. With \textsc{ByzPy}'s distributed execution support, future work can evaluate Byzantine-learning algorithms at larger scale and under more realistic distributed settings, including varying network latency and bandwidth, heterogeneous resources, alternative communication topologies, and machine-level faults.

\section{Conclusion}
\label{sec:conclusion}

We presented \textsc{ByzPy}, a multi-backend actor system for scalable Byzantine-robust learning. \textsc{ByzPy} unifies robust aggregation, attacks, pre-aggregation, and training across parameter-server and peer-to-peer architectures while supporting CPU, GPU, heterogeneous, and remote execution through a common programming model.

Our evaluation shows that \textsc{ByzPy} closely matches ByzFL across operator outputs and end-to-end training behavior while enabling substantially more scalable execution. Intra-operator parallelism accelerates compute-intensive Byzantine operators by up to $17.6\times$, shared-memory handles reduce large-tensor dispatch overhead by up to $9.7\times$, and distributed execution scales the same training program from a single host to 65 machines. Chunked execution also enables a ResNet-50 Byzantine-training workload that exceeds the memory requirements of ByzFL's monolithic implementation.

Together, these results show that Byzantine-learning experiments need not remain confined to single-process simulation. \textsc{ByzPy} provides a systems substrate for evaluating Byzantine-resilient algorithms across heterogeneous resources and realistic distributed execution settings.

\bibliography{refs}

\end{document}